\documentclass[onecolumn]{IEEEtran}

\usepackage[T1]{fontenc}
\usepackage{booktabs}
\usepackage{array}
\usepackage{placeins}
\usepackage{url}
\usepackage{amsmath}
\usepackage{multicol}
\usepackage{tikz}
\usetikzlibrary{arrows.meta,positioning,fit,backgrounds,calc}

\newcommand{\pct}[1]{#1\%}

\renewcommand{\arraystretch}{0.92}

\newenvironment{tightitems}
  {\begin{list}{$\bullet$}{%
     \setlength{\leftmargin}{1.4em}\setlength{\labelwidth}{0.9em}%
     \setlength{\labelsep}{0.5em}\setlength{\itemsep}{0pt}%
     \setlength{\parsep}{0pt}\setlength{\topsep}{2pt}%
     \setlength{\partopsep}{0pt}}}
  {\end{list}}

\definecolor{agentfill}{RGB}{30,136,229}   \definecolor{agentline}{RGB}{21,101,192}
\definecolor{filefill}{RGB}{255,183,77}    \definecolor{fileline}{RGB}{245,124,0}
\definecolor{knowfill}{RGB}{156,204,101}   \definecolor{knowline}{RGB}{85,139,47}
\definecolor{knowdark}{RGB}{124,179,66}
\definecolor{progfill}{RGB}{156,39,176}    \definecolor{progline}{RGB}{106,27,154}
\definecolor{resfill}{RGB}{229,57,53}      \definecolor{resline}{RGB}{183,28,28}
\definecolor{askfill}{RGB}{144,202,249}    \definecolor{askline}{RGB}{30,136,229}
\definecolor{errline}{RGB}{229,57,53}
\definecolor{in1}{RGB}{30,136,229}  \definecolor{in2}{RGB}{124,179,66} \definecolor{in3}{RGB}{245,124,0}
\definecolor{in4}{RGB}{156,39,176}  \definecolor{in5}{RGB}{229,57,53}   \definecolor{in6}{RGB}{117,117,117}
\definecolor{cmpblue}{RGB}{30,136,229}     \definecolor{cmporange}{RGB}{229,57,53}
\definecolor{cmpgrey}{RGB}{97,97,97}
\tikzset{
  stage/.style   = {draw=agentline, fill=agentfill, text=white, rounded corners=2pt, align=center, font=\small,
                    minimum height=5.5mm, inner xsep=4pt, inner ysep=1.5pt},
  q/.style       = {draw=askline, fill=askfill, align=center, font=\scriptsize,
                    minimum height=5mm, inner xsep=3pt, inner ysep=1.5pt},
  form/.style    = {draw=resline, rounded corners=2pt, fill=resfill, text=white, align=center,
                    font=\scriptsize, minimum height=5mm, inner xsep=3pt, inner ysep=1.5pt},
  yn/.style      = {font=\scriptsize, inner sep=1pt},
  art/.style     = {draw=fileline, fill=filefill, dashed, align=center, font=\scriptsize,
                    minimum height=5mm, inner xsep=3pt, inner ysep=1.5pt},
  store/.style   = {draw=knowline, fill=knowfill, rounded corners=6pt, align=center, font=\small,
                    minimum height=6.5mm, inner ysep=1.5pt},
  prog/.style    = {draw=progline, fill=progfill, text=white, rounded corners=2pt, align=center,
                    font=\scriptsize, inner xsep=4pt, inner ysep=1.5pt},
  calc/.style    = {draw=askline, fill=askfill, rounded corners=2pt, align=center,
                    font=\scriptsize, minimum height=5mm, inner xsep=4pt, inner ysep=1.5pt},
  step/.style    = {align=left, font=\scriptsize},
  flow/.style    = {-{Latex[length=2mm]}, thick},
  thin flow/.style = {-{Latex[length=1.6mm]}, thin},
  call/.style    = {-{Latex[length=1.8mm]}, semithick, draw=agentline},
  load/.style    = {-{Latex[length=1.8mm]}, semithick, draw=knowline},
  err/.style     = {-{Latex[length=1.8mm]}, semithick, draw=errline},
  data/.style    = {-{Latex[length=1.8mm]}, semithick, draw=black!75},
}

\begin{document}

\title{An LLM Agent Pipeline for Porting\\
Desktop Software to HarmonyOS PC}

\author{%
\IEEEauthorblockN{Ergun Bi\c{c}ici}\\[3pt]
\IEEEauthorblockA{Intelligent Application Development, \\
Huawei Turkey R\&D Center, \\
Istanbul, Turkey\\
\url{ergun.bicici@huawei.com}}}

\maketitle

\begin{abstract}
Moving a desktop program to HarmonyOS PC takes more than recompiling, because the target
might lack the capabilities the program assumes. A build can succeed but still leave the program unable to run, and
ports stall on replacing the missing capabilities. We extend and evaluate a porting plugin from Huawei headquarters that carries out the construction as a
pipeline of large language model (LLM) agents. Two things decide what a port must do: how the software is delivered, and
the platform capabilities it needs. Because the plugin keeps them apart, a new delivery form or a new capability can be added
without changing the other. Across twelve ports of Java, Go and C/C++ software, five reached a
complete adaptation and eight of the ten checked on a device passed. The plugin's knowledge base answered 41 of the ports' 85 capability decisions (\pct{48.2}). Every stage instruction but one stayed under 120 lines, with what differs
between programs held in 4,396 documents loaded as needed. We scored three sets of ports with a
weighted verification score, which counts a blocker closed only when a resolved issue or an applied
patch records its fix. The \emph{manual fixes} read the knowledge base, and the team fixed them by
hand over several rounds. Twelve of the thirteen manual fixes received an overall pipeline accuracy
of 80.2 on average. The \emph{clean builds} ported eleven programs again from their original source,
without the knowledge from earlier ports. The device check passed nine of the ten clean builds it
ran on, and ten clean builds received an accuracy of 78.3 on average. The \emph{latest builds}
ported eight programs once and without human input, on the plugin's integration branch with 41 of
the team's open pull requests merged. The latest builds received an accuracy of 73.2 on average and
used 22 times fewer LLM tokens than the manual fixes.
\end{abstract}


\section{Introduction}

HarmonyOS PC is Huawei's desktop operating system, built on the open source OpenHarmony
platform rather than on Linux, Windows or macOS, which most desktop open source software
targets. The HarmonyOS PC development kit links programs against the C standard library musl instead of
the GNU library glibc that Linux desktops use. When a program calls a glibc function outside
the C and POSIX standards, the program compiles but fails to link. HarmonyOS PC applications run inside a sandbox that limits
starting other binaries and reaching paths outside their own storage, and the windowing, audio
and desktop services a desktop program expects are absent or reached through different
interfaces~\cite{ohosndk}. A port therefore has two parts: making the build succeed, which takes
\emph{patches}, changes to the program's source and build files for the target's toolchain, and making the program run, which takes a substitute for
each capability the target lacks. For example, every audio backend of VLC drives a sound system
HarmonyOS lacks.

A desktop program can reach HarmonyOS PC in two ways. The first translates the program into
ArkTS, the HarmonyOS application language, and rebuilds its interface natively. The second keeps
the original source, builds it on a desktop machine for the target's processor, which is called
cross compiling, and replaces only the capabilities the target lacks. We take the second approach in this work. Table~\ref{tab:options} compares the two approaches.
Porting does better on every row the ports can measure, and translation gives a native interface.
A program in Java or JavaScript also needs its language's \emph{runtime}, the program that executes
it, such as the Java virtual machine. When the target cannot run that runtime, translation is the
only option.

The \emph{porting plugin} cross compiles the original source, and we
ran the porting experiments and improved the plugin through substantial research and development. The plugin works in four \emph{stages}, where each stage is one step of a pipeline and is run
by a large language model (LLM) agent with its own written instructions. The stages make the build
succeed and the program run, and a \emph{port} is one run of all four stages over one program. 

Two things decide what a port must do: its delivery form, which is how the software is delivered, and the platform capabilities it depends on. The plugin's design rule is to keep the two apart. We contribute the separation and its three rules (Section~\ref{sec:design}), the plugin with our
improvements (Section~\ref{sec:plugin}) and a twelve-port corpus (Section~\ref{sec:results}).

\subsection{Related work}

Generating code for this platform is hard for current LLMs: Erku\c{s} et
al.~\cite{erkus2026arkts} benchmark 21 LLMs on 300 ArkTS prompts and report a best
first-attempt pass rate of \pct{22.7}, and Aytekin et al.~\cite{aytekin2026ecosystem} feed
compiler errors back to raise that to about \pct{91}, which measures whether the code
compiles, not whether it behaves.

\begin{table}[!t]
\caption{Comparison of translating a desktop program into ArkTS with porting its original source
to HarmonyOS PC. The numbers of the port column come from the twelve ports of
Section~\ref{sec:results}.}
\label{tab:options}
\centering\scriptsize
\renewcommand{\arraystretch}{1.3}
\begin{tabular}{p{38mm}p{55mm}p{59mm}}
\toprule
& Translate to ArkTS & Port the source \\
\midrule
Effort & a full rewrite & 87 patches, over 12 ports \\
What the LLM must do & generate ArkTS, best reported first attempt
  \pct{22.7}~\cite{erkus2026arkts} & repair the build, substitute capabilities \\
Programs handled & any program or application & any program or application; here C/C++, Go
  and Java, 19.3 to 891.8 thousand lines \\
Runtime on the target & the ArkTS runtime only & the language runtime, shipped when the device lacks it \\
Interface & native ArkUI, rebuilt by hand & the original toolkit, such as Qt, on the target \\
Test oracle & lost, the program's own suite no longer applies &
  kept, the same suite runs on source and target \\
Evidence of behaviour & compiling code, about \pct{91} after compiler feedback~\cite{aytekin2026ecosystem} &
  device tests and a device check that passed 8 of 10 ports \\
New release of the program & translated again & the patches reapplied to the new source \\
No desktop interface & nothing to translate, and 4 of the 12 programs ship none &
  handled by the same pipeline \\
\bottomrule
\end{tabular}
\end{table}

ArkAdapter~\cite{arkadapter} is the closest work to ours. ArkAdapter drives an LLM to translate TypeScript or JavaScript libraries into ArkTS, backed by a store of adaptation
knowledge. Of the 79 libraries ArkAdapter ported, 70 compiled, passed their tests and were approved by the reviewers of OpenHarmony's central library repository. ArkAdapter takes the translation route of Table~\ref{tab:options}, which works for libraries
the ArkTS runtime can host but not for our native programs.

When the target offers what the source assumed, portability is
cheap~\cite{tanenbaum1978portability}. Most automated migration work addresses mobile
interfaces, where the target does offer it:
GUIMigrator~\cite{guimigrator} transpiles Android layouts into Compose and SwiftUI, which offer
comparable building blocks. In our ports, the target often lacks a capability altogether: HarmonyOS has none of the sound systems that VLC's audio backends drive, and the port must therefore substitute the capability, not rename a call.

HireBuild~\cite{hirebuild} repairs builds by learning fixes from one build system's history,
and CiD~\cite{cid} works out which platform interfaces an application may safely call from a
platform's version history. Both tools cover part of our adapt stage (stage 3) but assume one platform with a known interface
history, while a port carries a program from one platform to another.

SWE-bench~\cite{swebench} tests agents on real repository issues, and
Reflexion~\cite{reflexion} shows that an agent recording what went wrong does better when it
retries the same task. Like the Experience Factory~\cite{experiencefactory}, the plugin instead carries
lessons to other programs and other people.

\section{Design}
\label{sec:design}

\subsection{Delivery form and capability domain}

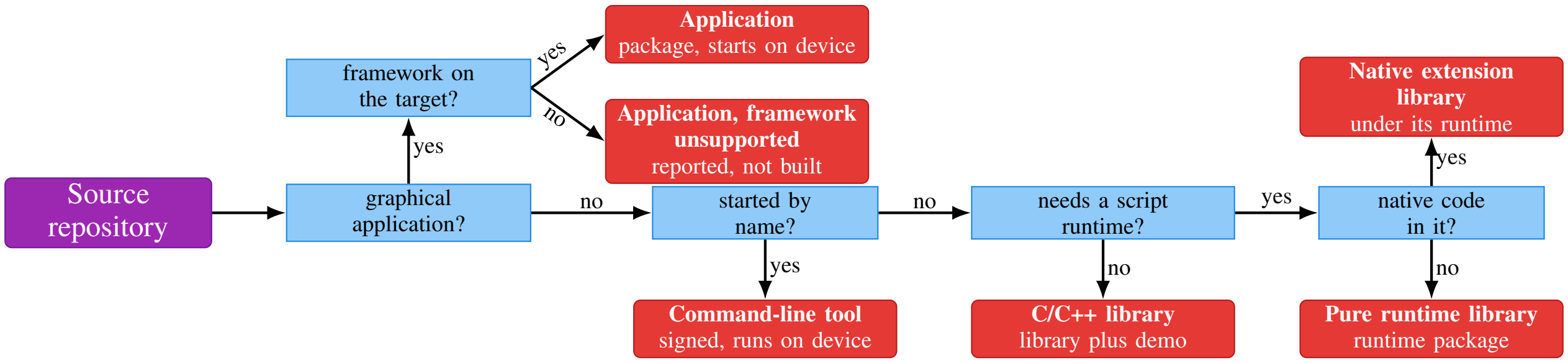
\begin{figure}[!t]
\centering
\begin{tikzpicture}[x=1mm, y=0.95mm]

\node[prog, font=\small, minimum width=22mm, minimum height=5.5mm] (src) at (2,0) {Source\\repository};
\node[q,     minimum width=26mm] (q1)  at (34,0)  {graphical\\application?};
\node[q,     minimum width=26mm] (q2)  at (34,14) {framework on\\the target?};
\node[q,     minimum width=24mm] (q3)  at (72,0)  {started by\\name?};
\node[q,     minimum width=28mm] (q4)  at (108,0) {needs a script\\runtime?};
\node[q,     minimum width=24mm] (q5)  at (143,0) {native code\\in it?};

\node[form, minimum width=28mm] (app)  at (69,20)
  {\textbf{Application}\\package, starts on device};
\node[form, minimum width=28mm] (appu) at (69,8)
  {\textbf{Application, framework}\\\textbf{unsupported}\\reported, not built};
\node[form, minimum width=28mm] (cli)  at (72,-13)
  {\textbf{Command-line tool}\\signed, runs on device};
\node[form, minimum width=28mm] (cpp)  at (108,-13)
  {\textbf{C/C++ library}\\library plus demo};
\node[form, minimum width=28mm] (nat)  at (143,13)
  {\textbf{Native extension}\\\textbf{library}\\under its runtime};
\node[form, minimum width=28mm] (pure) at (143,-13)
  {\textbf{Pure runtime library}\\runtime package};

\draw[flow] (src) -- (q1);
\draw[flow] (q1.north) -- node[yn, right] {yes} (q2.south);
\draw[flow] (q2.east) -- node[yn, above, sloped, pos=0.4] {yes} (app.west);
\draw[flow] (q2.east) -- node[yn, below, sloped, pos=0.4] {no} (appu.west);
\draw[flow] (q1.east) -- node[yn, above] {no} (q3.west);
\draw[flow] (q3.south) -- node[yn, right] {yes} (cli.north);
\draw[flow] (q3.east) -- node[yn, above] {no} (q4.west);
\draw[flow] (q4.south) -- node[yn, right] {no} (cpp.north);
\draw[flow] (q4.east) -- node[yn, above] {yes} (q5.west);
\draw[flow] (q5.north) -- node[yn, right] {yes} (nat.south);
\draw[flow] (q5.south) -- node[yn, right] {no} (pure.north);
\end{tikzpicture}
\caption{Route by which the analyse stage (stage 1) assigns one of the six delivery forms. Light blue
boxes are the questions stage 1 asks of the source, and red boxes give each delivery form and
what the port must produce.}
\label{fig:forms}
\end{figure}

The \emph{delivery form} is the form the port must produce on the target, such as an installable
application or a command-line tool. A \emph{capability domain} is one platform capability the software depends on and the
target may not provide, such as a window, an audio output or a clipboard; below we call it a
\emph{capability}. There are six
delivery forms, told apart by what the port must produce and how the result is started, not by programming language. Figure~\ref{fig:forms} shows how the first stage of the pipeline picks one. A port is described by its delivery form and its set of capabilities, and the
programming language determines neither. For example, cJSON and NotepadNext are both C/C++, but cJSON is
delivered as a library and needs nothing from the platform, while NotepadNext is delivered as
an application and needs a window, a clipboard and printing.

\subsection{Three rules the plugin follows}

\begin{figure}[!t]
\centering
\begin{tikzpicture}[x=1mm, y=1mm,
  adapter/.style = {draw=knowline, fill=knowfill, rounded corners=2pt, align=center, font=\scriptsize,
                    minimum width=30mm, minimum height=6mm, inner ysep=0.5pt}]

\node[adapter] (py) at (17,0)  {Python C extensions\\245 lines};
\node[adapter] (rs) at (51,0)  {Rust and PyO3\\68 lines};
\node[adapter] (nd) at (85,0)  {Node.js N-API\\102 lines};
\node[adapter] (jv) at (119,0) {Java JNI\\53 lines};
\node[adapter, dashed] (cg) at (153,0) {C/C++ and Go\\no adapter needed};

\node[draw=knowline, rounded corners=2pt, fill=knowdark, align=center, font=\scriptsize,
      minimum width=166mm, minimum height=6mm, inner ysep=0.5pt] (core) at (85,-9)
  {\textbf{Shared build core}, written once\\
   compiler toolchain and system headers $\cdot$ binary signing $\cdot$
   installing on the device $\cdot$ testing on the device};

\foreach \a in {py, rs, nd, jv, cg} \draw[load] (\a.south) -- (\a.south |- core.north);

\end{tikzpicture}
\caption{The shared build core that every port of native code uses, and the adapter that each
language adds to the core, with the adapter's size. An adapter says how to run the language's
build and load the result.}
\label{fig:core}
\end{figure}
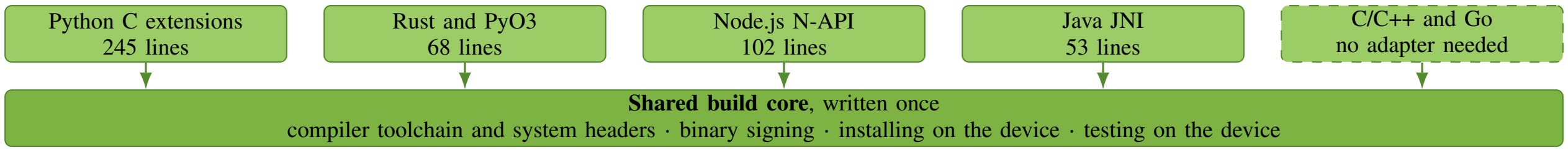

\begin{tightitems}

\item \emph{Keep the pipeline separate from the cases.} A \emph{case} is one kind of porting
situation, such as a Qt application or a Go command-line tool. The stages are the same for
every case, and what differs between cases goes into \emph{knowledge files}, each recording a
lesson about this target that holds beyond the port that learned it.

\item \emph{Keep the delivery form separate from the capabilities.} The six delivery forms are listed in one table and each capability has its own file; adding a
delivery form never touches a capability file, and adding a capability never touches
the table.

\item \emph{Keep the shared build core separate from the per-language layer.} The build
core is written once and holds what every port of native code needs, and each language adds only
a thin adapter (Figure~\ref{fig:core}).

\end{tightitems}

Each stage's agent follows a \emph{stage instruction}, a file that describes the stage's work.
Keeping these files short enforces the first rule: an instruction longer than about 120 lines
has usually absorbed material specific to some cases, and that material belongs in a knowledge
file. Every stage instruction but one keeps to the limit: the analyse stage's has 121 lines, and
those of the adapt and test-case stages have 118 and 117. The coordinating agent's instruction has
140 lines, and one agent outside the pipeline, a test agent, has 139. A desktop application follows
a flow of its own: its analyse agent has 114 lines, its other two agents have 25 and 27, and its
workflow file has 61.

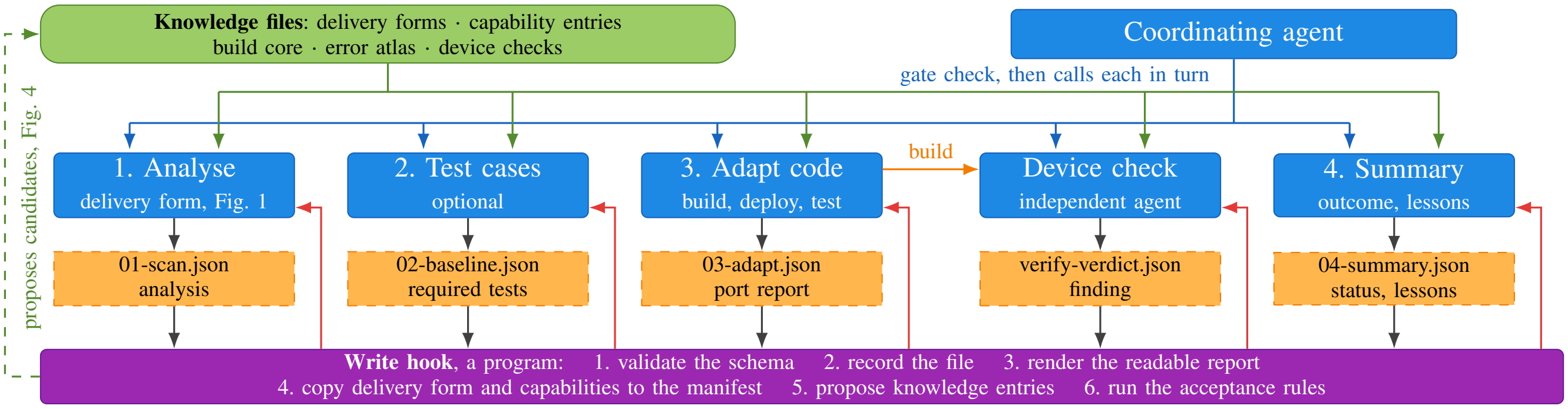
\begin{figure}[!t]
\centering
\begin{tikzpicture}[x=1mm, y=1mm]

\node[store, font=\scriptsize, minimum width=78mm] (know) at (41,24)
  {\textbf{Knowledge files}: delivery forms $\cdot$ capability entries\\
   build core $\cdot$ error atlas $\cdot$ device checks};
\node[stage, minimum width=50mm] (coord) at (136,24) {Coordinating agent};

\node[stage, minimum width=27mm] (s1)  at (17,7)  {1. Analyse\\\scriptsize delivery form, Fig.~\ref{fig:forms}};
\node[stage, minimum width=27mm] (s2)  at (50,7)  {2. Test cases\\\scriptsize optional};
\node[stage, minimum width=27mm] (s3)  at (83,7)  {3. Adapt code\\\scriptsize build, deploy, test};
\node[stage, minimum width=27mm] (dev) at (121,7) {Device check\\\scriptsize independent agent};
\node[stage, minimum width=27mm] (s4)  at (154,7) {4. Summary\\\scriptsize outcome, lessons};

\node[art, minimum width=27mm] (a1) at (17,-3.5)  {01-scan.json\\analysis};
\node[art, minimum width=27mm] (a2) at (50,-3.5)  {02-baseline.json\\required tests};
\node[art, minimum width=27mm] (a3) at (83,-3.5)  {03-adapt.json\\port report};
\node[art, minimum width=27mm] (av) at (121,-3.5) {verify-verdict.json\\finding};
\node[art, minimum width=27mm] (a4) at (154,-3.5) {04-summary.json\\status, lessons};

\node[prog, minimum width=171mm] (hook) at (87.5,-14.5)
  {\textbf{Write hook}, a program: \quad 1. validate the schema \quad 2. record the file \quad
   3. render the readable report\\
   4. copy delivery form and capabilities to the manifest \quad 5. propose knowledge entries
   \quad 6. run the acceptance rules};

\draw[agentline, semithick] (coord.south) -- (136,14);
\draw[agentline, semithick] (12,14) -- (149,14);
\foreach \x in {12, 45, 78, 116, 149} \draw[call] (\x,14) -- (\x,11);
\node[font=\scriptsize, text=agentline, anchor=east] at (134.5,19.3) {gate check, then calls each in turn};

\draw[knowline, semithick] (know.south) -- (41,17.5);
\draw[knowline, semithick] (22,17.5) -- (159,17.5);
\foreach \x in {22, 55, 88, 126, 159} \draw[load] (\x,17.5) -- (\x,11);

\foreach \s/\a in {s1/a1, s2/a2, s3/a3, dev/av, s4/a4} \draw[data] (\s.south) -- (\a.north);
\foreach \a in {a1, a2, a3, av, a4} \draw[data] (\a.south) -- (\a.south |- hook.north);

\foreach \x/\s in {33.5/s1, 66.5/s2, 99.5/s3, 137.5/dev, 170.5/s4}
  \draw[err] (\x,0 |- hook.north) -- (\x,4.5) -- (\s.east |- 0,4.5);

\draw[-{Latex[length=1.8mm]}, semithick, draw=fileline] (s3.east |- 0,8.8) -- (dev.west |- 0,8.8);
\node[font=\scriptsize, text=fileline, anchor=south] at (102,8.8) {build};

\draw[load, dashed] (hook.west) -- (-2,-14.5) -- (-2,24) -- (know.west);
\node[font=\scriptsize, text=knowline, rotate=90, anchor=north] at (-1.4,4.5)
  {proposes candidates, Fig.~\ref{fig:knowledge}};

\end{tikzpicture}
\caption{The port pipeline of four stages and the device check, with the write hook that checks
every stage file. Blue boxes are agents, orange boxes are the files they write, the purple box is the
write hook, and the lime green box holds the knowledge files. The arrows show calls by the coordinating
agent (blue), knowledge loads (lime green), file writes (black), validation errors returned to the
writing agent (red), the build that the device check takes (orange) and lessons proposed for the
review of Figure~\ref{fig:knowledge} (dashed).}
\label{fig:pipeline}
\end{figure}

\section{The Plugin}
\label{sec:plugin}

\subsection{Stages, gate checks and knowledge files}

The plugin deploys seven agents: the coordinator, the four stages, the device check
(Section~\ref{sec:accept}) and a
repair agent for the Qt toolkit. The coordinating agent copies the source into the port's \emph{workspace}, the folder that holds
the ported program, its patches, its build outputs and the stage files. The coordinating agent also
records the
available toolchains and devices in an \emph{environment probe}, and calls the stages in order.

Stage 1 analyses the source, decides the delivery form by the route in
Figure~\ref{fig:forms}, works out which capabilities are needed and what state each is in on
the target, and judges whether the port is feasible. Stage 2 is optional and builds the set of
tests the port must pass. Stage 3 cross compiles the program, deploys it and repairs what fails, for at most five
rounds, after which the summary records the port as partial. 

In every run where stage 1 wrote its analysis, stage 4 runs last and writes the summary, even
after a later stage failed, because a failed run still has lessons. The summary takes the final status from device-side fields, not the report of the adapt stage (stage 3), and zero failing tests is not enough: the passing tests
must also exercise the code built for the target.

Before each stage, the coordinating agent runs a gate check (Figure~\ref{fig:pipeline}) that
reads the stage's own file from any earlier run, the files earlier stages wrote, and the environment probe. When the stage's own file is complete and newer than its inputs, the gate skips the stage;
otherwise the gate runs the stage, blocks it or asks the operator. When stage 1 rules
a port infeasible, the gate blocks stages 2 and 3 and the run goes straight to the summary; a
missing analysis file is the only hard stop and blocks the summary too. The operator is asked in
two cases: whether to supply a missing toolchain, device or signing material or skip device verification, and whether SDK interfaces that may provide a capability the
analysis marked unavailable are usable.

The test-case stage (stage 2) determines the tests the port is judged against. Stage 2 selects the program's own
tests, takes the library's public interface as the denominator for coverage, drops tests that
exercise only the source platform, and writes new tests for each part of the public interface that no existing test
covers. The adapt stage (stage 3) does not choose these tests, because it is the stage being judged and could
otherwise pick tests it passes. When the plugin is started from its command line, a person must
also approve the analysis and porting plan, and any repair that would change a test. Seven of the twelve ports first ran the tests on the source platform. Only \pct{57.8} of JMeter's
tests passed there, and \pct{81.1} of Gatling's, yet none failed: JMeter's other tests are
disabled in JMeter itself or need services the build machine lacked, and Gatling's run only on the
device. A suite assumed to pass in full would therefore have blamed those ports for tests that never
ran.

The knowledge files are 4,396 Markdown documents with 316,925 lines in fifteen areas. Each knowledge file opens with a header listing the situations and error messages that call
for it, and a stage reads these headers to decide what to load. Four areas hold most of the
lines. The \emph{error atlas} has 257,215 lines and indexes 3,833 known errors by words of the
message that the compiler, linker or loader prints, with one file per error giving its cause and
the fix that worked. The platform's device-porting documentation has 24,837 lines, the shared
build core 19,867 and the platform capabilities 4,176.

\subsection{Stage files and the write hook that checks them}

Each stage writes one structured file, which the next stage reads. A run can therefore resume at any stage,
and every claim can be checked. The \emph{write hook} is a program that the host tool runs on every write. The hook validates each stage file against its schema, records it in the run's file list, renders it into a readable report and, for the
summary, extracts the proposed lessons. The acceptance rules of Section~\ref{sec:accept} run last. When
validation fails, the hook appends the errors to the agent's output, and the LLM rewrites the
file, which triggers the hook again. Every measure in Table~\ref{tab:runs} comes from the reports of stages 1, 3 and 4.

\subsection{Acceptance criteria and evidence for capabilities}
\label{sec:accept}

Because a file can be well formed and still claim something that did not happen, 99 acceptance rules check what the files claim. The rules ask whether the built files are on disk and built for the right architecture,
whether a command-line delivery produced evidence of running and an application delivery an
installable package, whether the declared environment blockers agree with the recorded probe,
and whether the built library provides or delegates each symbol its headers promise.

The rules only warn: the write hook shows each warning to the agent that wrote the file, and
the agent decides whether to correct it. Whether a port works is decided from evidence. A window requires a screenshot showing
something drawn on the screen, sound output requires a recording of the audio path, and every
other capability requires the device's own log. A port must produce the strongest evidence any of its capabilities requires.
The \emph{device check} is a separate LLM agent that reruns the port's tests on the device
and records whether the port passes, its \emph{finding}. The device check starts with a fresh LLM context and sees only the delivery form
and tests from stages 1 and 2 and its own device evidence, never the conversation or
explanations of the adapt stage (stage 3).
The device check fails a port whose evidence is missing or ambiguous. New evidence collected on the device invalidates a finding, but a status change by the port does
not, because the finding never depends on that status.

\subsection{The knowledge cycle}

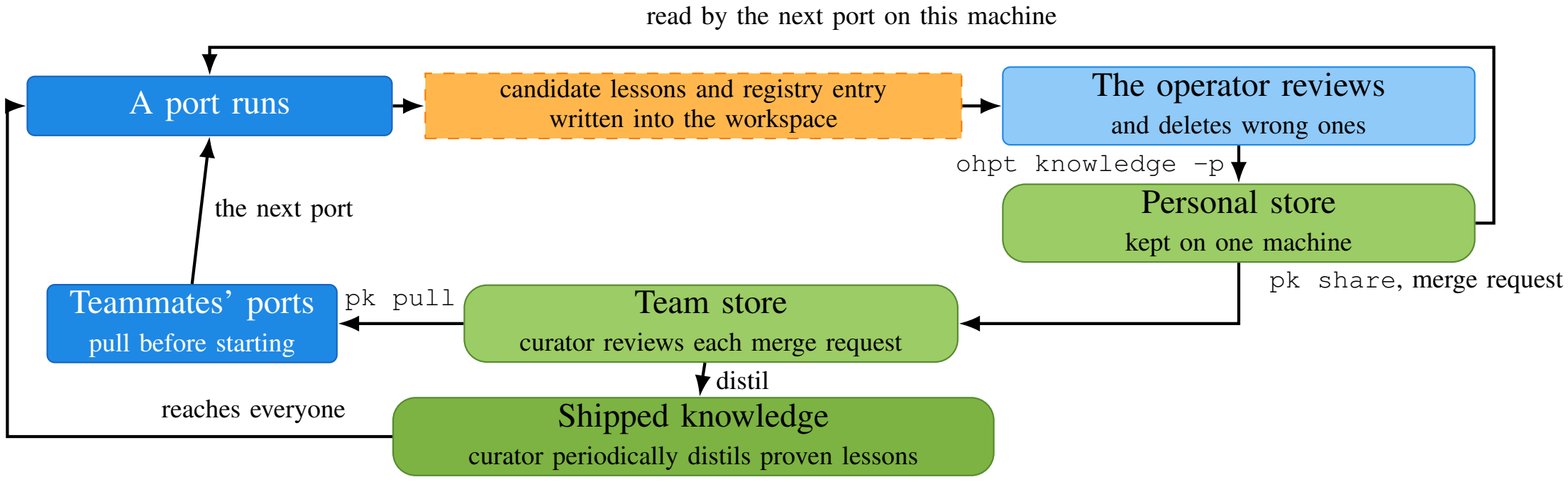
\begin{figure}[!t]
\centering
\begin{tikzpicture}[x=0.82mm, y=0.78mm]

\node[stage, minimum width=34mm] (run)    at (17,0)  {A port runs};
\node[art,   minimum width=50mm] (cand)   at (72,0)
  {candidate lessons and registry entry\\written into the workspace};
\node[calc, font=\small, minimum width=44mm, minimum height=5.5mm] (review) at (134,0)
  {The operator reviews\\\scriptsize and deletes wrong ones};

\node[store, minimum width=44mm] (personal) at (134,-14)
  {Personal store\\\scriptsize kept on one machine};

\node[store, minimum width=46mm] (shared) at (74,-26)
  {Team store\\\scriptsize curator reviews each merge request};
\node[stage, minimum width=27mm] (team)   at (15,-26)
  {Teammates' ports\\\scriptsize pull before starting};

\node[store, minimum width=56mm, fill=knowdark] (plugin) at (72,-39.5)
  {Shipped knowledge\\\scriptsize curator periodically distils proven lessons};

\draw[flow] (run) -- (cand);
\draw[flow] (cand) -- (review);
\draw[flow] (review) -- node[left, font=\scriptsize] {\texttt{ohpt knowledge -p}} (personal);
\draw[flow] (personal.south) -- (134,-26) -- (shared.east);
\node[font=\scriptsize, anchor=west] at (136,-21) {\texttt{pk share}, merge request};
\draw[flow] (personal.east) -- (163,-14) -- (163,7) -- (17,7) -- (run.north);
\node[font=\scriptsize, anchor=south] at (90,7.5) {read by the next port on this machine};
\draw[flow] (shared) -- node[above, font=\scriptsize] {\texttt{pk pull}} (team);
\draw[flow] (team.north) -- node[right, font=\scriptsize] {the next port} (run.south);
\draw[flow] (shared) -- node[right, font=\scriptsize] {distil} (plugin);
\draw[flow] (plugin.west) -- (-6,-39.5) -- (-6,0) -- (run.west);
\node[font=\scriptsize, anchor=south] at (22,-39.5) {reaches everyone};

\end{tikzpicture}
\caption{The knowledge cycle, the route by which a port's lessons reach later ports. Blue boxes are
ports, lime green boxes are knowledge stores, the dashed box holds the files a run writes, and the light blue
box is the operator's review. The route through the personal store carries the knowledge reuse of
Section~\ref{sec:method}.}
\label{fig:knowledge}
\end{figure}

Figure~\ref{fig:knowledge} shows the knowledge cycle, the route lessons take from one port to
later ports. When the summary file passes validation, the hook
writes the run's proposed lessons and a \emph{registry entry} into the workspace. A registry
entry records the library the port produced and where its built files are, so that a later port
depending on that library can reuse it instead of porting it again.
Each proposed lesson is a \emph{candidate}: the operator reviews it and deletes it if it is
wrong. The command \texttt{ohpt knowledge -p} then copies the remaining lessons into a
personal store, which the next port on that machine reads at the same priority as the plugin's
own knowledge. When a port succeeds and the independent finding confirms it, the port's registry
entry skips that review and enters the personal store automatically. The team store is a git repository: \texttt{pk share} pushes the lessons as a merge request,
the knowledge curator reviews it, and teammates fetch it with \texttt{pk pull}. Together, the plugin's knowledge files and the
personal and team stores make up the \emph{knowledge base} (KB) that the stages read.

The twelve runs proposed 101 lessons: 67 about the platform in general and 34 about adapting
one program. When the last of the twelve ports began, the team store held 14 lessons, 4 capability entries and 3 registry entries. A capability entry
describes one capability and its substitute on the target.  

\section{Results}
\label{sec:results}

\begin{table}[!t]
\caption{Outcomes of the twelve ports of the corpus.
\textbf{Adapt} and \textbf{Build} give the port's own final status, and \textbf{Device} gives the
finding of the device check. \textbf{Cap.} counts the capabilities the program depends on,
\textbf{From KB} counts those answered from the knowledge base (KB), and \textbf{Open} counts the
unresolved items of the port's summary.}
\label{tab:runs}
\centering\scriptsize
\begin{tabular}{llllccccrrrr}
\toprule
Port & Date & Ecosystem & Delivery form & Cap. & Adapt & Build & Device &
Patches & Open & From KB & Lessons \\
\midrule
Avidemux & 08-17 & C/C++ & application & 5 & partial & pass & fail & 2 & 16 & 0 & 2 \\
cJSON & 09-08 & C/C++ & C/C++ library & 0 & partial & pass & pass & 0 & 5 & 0 & 13 \\
cppcheck & 08-25 & C/C++ & application & 10 & success & pass & pass & 31 & 22 & 4 & 5 \\
Gatling & 09-10 & Java & application & 7 & partial & pass & not run & 2 & 12 & 6 & 13 \\
Git LFS & 08-27 & Go & CLI tool & 4 & success & pass & pass & 0 & 9 & 0 & 12 \\
GitLab Runner & 09-04 & Go & CLI tool & 10 & success & pass & pass & 6 & 10 & 5 & 8 \\
JD-GUI & 09-21 & Java & application & 10 & partial & pass & pass & 1 & 16 & 6 & 5 \\
Jenkins & 09-07 & Java & CLI tool & 8 & success & pass & pass & 2 & 13 & 8 & 10 \\
JMeter & 08-27 & Java & CLI tool & 1 & partial & pass & not run & 1 & 8 & 1 & 6 \\
NotepadNext & 08-26 & C/C++ & application & 8 & success & pass & pass & 3 & 17 & 3 & 5 \\
SoapUI & 08-27 & Java & application & 8 & partial & pass & pass & 1 & 6 & 3 & 2 \\
VLC & 08-27 & C/C++ & application & 14 & partial & pass & fail & 38 & 22 & 5 & 20 \\
\bottomrule
\end{tabular}
\end{table}

\subsection{Porting data and LLM}
\label{sec:method}

The \emph{corpus} is the set of twelve ports in Table~\ref{tab:runs}. When a program was ported more than once, only the latest state counts. The corpus covers
three language ecosystems, seven build systems and three of the six delivery forms. We compute
every number from the runs' own files and the plugin's current source.

The plugin runs inside an LLM coding tool, such as Claude Code, OpenCode or DevEco Code, and the
tool drives every agent with a commercial LLM. Naming the LLM was optional, and three ports named
it: two recorded Claude Opus 5 and one recorded Claude Fable 5.1.

A port reaches a \emph{complete adaptation}, shown as success in Table~\ref{tab:runs}, when no
test failed on the device and the passing tests exercised the code built for the target. A pass of
the device check means that the device evidence covered each of the port's capabilities with the
kind of evidence Section~\ref{sec:accept} requires. The device check failed the two media
applications on their own evidence: VLC's evidence shows its interface but no media playing,
because its package held no working video or audio output, and Avidemux showed a decoded frame on
screen but its evidence missed one of three required capabilities and left another undetermined.

Each capability decision records where its answer came from: the KB or a judgement during
the run. The KB answered 41 of the 85 decisions (\pct{48.2}), and its share rises over time. Eleven ports
depend on at least one capability; cJSON depends on none. The KB answered 8 of the 28 decisions
of the first five of these ports (\pct{29}) and 33 of the 57 of the last six (\pct{57.9}),
ordered by the dates in Table~\ref{tab:runs}.
The later ports are mostly Java, however, and language separates the shares more than time
does: \pct{70.6} of the Java ports' decisions came from the KB against \pct{33.3} for the
others.

\subsection{Pipeline accuracy, LLM tokens and active hours}
\label{sec:accuracy}

\begin{figure}[!t]
\centering
\begin{tikzpicture}[x=1mm, y=1mm]

\node[art, minimum width=50mm, draw=in1, fill=in1!35, line width=0.6pt] (scan)  at (25,0)     {01-scan.json: analysis of stage 1};
\node[art, minimum width=50mm, draw=in2, fill=in2!35, line width=0.6pt] (tree)  at (25,-5.6)  {workspace and source tree};
\node[art, minimum width=50mm, draw=in3, fill=in3!35, line width=0.6pt] (adapt) at (25,-11.2) {03-adapt.json: report of stage 3};
\node[art, minimum width=50mm, draw=in4, fill=in4!35, line width=0.6pt] (summ)  at (25,-16.8) {04-summary.json: summary of stage 4};
\node[art, minimum width=50mm, draw=in5, fill=in5!35, line width=0.6pt] (find)  at (25,-22.4) {verify-verdict.json: device check finding};
\node[art, minimum width=50mm, draw=in6, fill=in6!35, line width=0.6pt] (sess)  at (25,-34.5) {session records of the coding tool};

\node[calc, minimum width=49mm] (s1)   at (95,0)     {S1 Scan evidence, weight 13.5};
\node[calc, minimum width=49mm] (s2)   at (95,-5.6)  {S2 Blocker closure, weight 22.5};
\node[calc, minimum width=49mm] (s3)   at (95,-11.2) {S3 Artifact proof, weight 9};
\node[calc, minimum width=49mm] (s4)   at (95,-16.8) {S4 Test pass rate, weight 27};
\node[calc, minimum width=49mm] (s5)   at (95,-22.4) {S5 Independent verification, weight 18};
\node[calc, minimum width=49mm] (s6)   at (95,-28)   {S6 Acceptance rules, weight 10};
\node[calc, minimum width=49mm] (cost) at (95,-34.5) {LLM tokens, active hours};

\tikzset{in/.style={-{Latex[length=1.6mm]}, semithick, draw=#1}}
\draw[in=in1] (scan.east)  -- ([yshift=0.8mm]s1.west);
\draw[in=in2] (tree.east)  -- ([yshift=-0.8mm]s1.west);
\draw[in=in1] (scan.east)  -- ([yshift=1mm]s2.west);
\draw[in=in3] (adapt.east) -- (s2.west);
\draw[in=in4] (summ.east)  -- ([yshift=-1mm]s2.west);
\draw[in=in2] (tree.east)  -- ([yshift=0.8mm]s3.west);
\draw[in=in3] (adapt.east) -- ([yshift=-0.8mm]s3.west);
\draw[in=in3] (adapt.east) -- (s4.west);
\draw[in=in5] (find.east)  -- (s5.west);
\draw[in=in1] (scan.east)  -- ([yshift=1.5mm]s6.west);
\draw[in=in3] (adapt.east) -- ([yshift=0.5mm]s6.west);
\draw[in=in4] (summ.east)  -- ([yshift=-0.5mm]s6.west);
\draw[in=in5] (find.east)  -- ([yshift=-1.5mm]s6.west);
\draw[in=in6] (sess.east)  -- (cost.west);

\node[form, minimum width=42mm] (acc) at (151,-14)
  {\textbf{Pipeline accuracy} $A$, Eq.~\eqref{eq:accuracy}\\weighted mean of the scored steps,\\withheld below 85 of 100 points};
\foreach \s/\y in {s1/3, s2/1.8, s3/0.6, s4/-0.6, s5/-1.8, s6/-3}
  \draw[data] (\s.east) -- ([yshift=\y mm]acc.west);

\end{tikzpicture}
\caption{Inputs and step scores of the verification scorecard. Dashed boxes are the files the
scorecard reads, and light blue boxes are the step scores of Table~\ref{tab:steps}. Each arrow from an
input to a step has the input's colour, and black arrows lead to the pipeline accuracy.}
\label{fig:scorecard}
\end{figure}
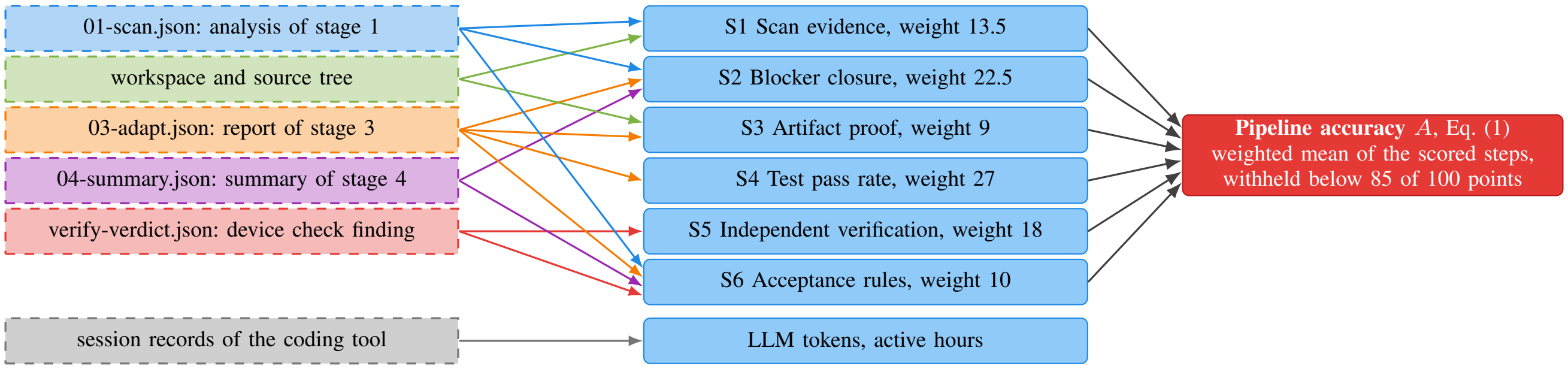

We ran a verification scorecard script over each finished port (Figure~\ref{fig:scorecard}).
No reference port exists to compare a port against. Machine translation performance prediction
predicts translation quality without a reference translation~\cite{bicici2022mtpps}, and the
verification of app migrations to HarmonyOS scores a migrated app from the pipeline's own
artifacts without a reference implementation~\cite{bicici2026hmos}. Our scorecard also reads only
the port's own files, which are the stage files: the
analysis of stage 1, the report of stage 3, the summary of stage 4 and the finding of the device
check. The device check is the separate LLM agent of Section~\ref{sec:accept} that judges each
port only from evidence collected on the device, such as screenshots of the program's window, the
device's own log and the results of tests run on the device. The scorecard computes five step scores from these files, and a sixth step score (S6) is computed
from the plugin's acceptance rules (Table~\ref{tab:steps}). For example, the \emph{test count rule} compares the number of test cases that stage 3 reports with the number on stage 2's list of required test
cases. For Gatling, stage 3 reported 36 test cases and stage 2 listed 267, and the rule warned.  Separately, the scorecard counts the port's LLM tokens and active hours from the coding
tool's session records. The token count sums the input and output tokens and the tokens written to
or read from the prompt cache, with every LLM call counted once. Active hours count the time agents
spent waiting for the LLM or running tools. Parallel agents count once, and an LLM wait over 10
minutes counts as idle. The program size counts non-blank source lines, without generated code.

 Stage 1 lists the problems it
expects the port to meet and calls them \emph{blockers}. Stage 1 gives each blocker a short
identifier, such as \texttt{B-01}, which later stages use to refer to it. For example,
VLC calls the thread function \texttt{pthread\_cancel}, which the target's C library lacks,
Gatling needs a Java runtime that the device does not have, and the build of JD-GUI fetches its
dependencies from a repository that has shut down. Stage 1 also lists the evidence for each
blocker and for each feature of the program it finds. Part of that evidence is \emph{file
references}. A file reference gives a file's path in the workspace and usually its \emph{referenced
lines}: the range of lines that holds the code behind the claim.
For example, a Git LFS blocker refers to one line of the source file \texttt{lfs/hook.go}, and a
GitLab Runner reference gives a range of lines in \texttt{commands/list.go}.

\begin{table}[!t]
\caption{The six steps of the verification scorecard, with each step's weight out of 100 points
and the formula of its score $x_s$ in Equation~\eqref{eq:accuracy}.}
\label{tab:steps}
\centering\footnotesize
\renewcommand{\arraystretch}{1.15}
\begin{tabular}{@{}l>{\raggedright\arraybackslash}p{16mm}c>{\raggedright\arraybackslash}p{17mm}>{\raggedright\arraybackslash}p{70mm}>{\raggedright\arraybackslash}p{36mm}@{}}
\toprule
No. & Step & Weight & Computed by & Score & Unscored when \\
\midrule
S1 & Scan evidence & 13.5 & script &
The score is $x = \mathit{ref}_{\mathrm{ok}} / \mathit{ref}$. Here $\mathit{ref}$ is the number of file references in stage 1's
evidence, and $\mathit{ref}_{\mathrm{ok}}$ is the number of these references whose file exists and contains
every referenced line. A file referenced twice counts twice. A failed reference shows a path or
line number that the LLM wrote from memory or from another version of the program. &
The scorecard has no source tree to read. \\
S2 & Blocker closure & 22.5 & script &
The score is $x = \mathit{block}_{\mathrm{fix}} / \mathit{block}$. Here $\mathit{block}$ is the number of stage 1 blockers, and
$\mathit{block}_{\mathrm{fix}}$ is the number of blockers whose identifier appears in stage 3's resolved issues or patch descriptions,
and in neither stage 3's remaining blockers nor the summary's remaining items. &
Stage 3's entries contain no stage 1 identifier; a reader then matches them by content. \\
S3 & Artifact proof & 9 & script &
The score is $x = \mathit{path}_{\mathrm{file}} / (\mathit{path} - \mathit{path}_{\mathrm{ign}})$. Here $\mathit{path}$ is the number of outputs
stage 3 claims, such as the library \texttt{libcjson.so}, one listed path each, $\mathit{path}_{\mathrm{file}}$ is the number of these paths that are files in the
workspace, and $\mathit{path}_{\mathrm{ign}}$ is the number of missing paths that the repository's ignore list
excludes. A directory or a path outside the workspace does not count as a file. &
The ignore list excludes every listed path. \\
S4 & Test pass rate & 27 & script &
The score is $x = t_{\mathrm{pass}} / t$. Here $t$ is the number of test cases in stage 3's
device test run, and $t_{\mathrm{pass}}$ is the number of cases that passed. A failed or skipped
case counts in $t$ only. &
Stage 3 recorded no executed device test run. \\
S5 & Independent verification & 18 & LLM agent &
The score is $x = c \cdot v$. Here $v$ is 1 when the device check passed
the port and 0 when it failed the port, and $c$ is its stated confidence: 1.0 high, 0.7 medium,
0.4 low. &
The device check passed the port without stating a confidence. \\
S6 & Acceptance rules & 10 & script &
The score is $x = (\mathit{acc} - \mathit{warn}) / \mathit{acc}$. Here $\mathit{acc}$ is the number of acceptance rules that apply to the
port's stage files, out of the 97 of the plugin's 99 rules that we use, and $\mathit{warn}$ is the number of these rules that raise a warning. &
No rule applies to the stage files. \\
\bottomrule
\end{tabular}
\end{table}

The pipeline accuracy is the weighted mean of the scored steps:
\begin{equation}
A = 100 \cdot \frac{\sum_{s \in S} w_s \, x_s}{\sum_{s \in S} w_s},
\label{eq:accuracy}
\end{equation}
where $S$ is the set of scored steps, $w_s$ is the weight of step $s$, and $x_s$ is the score of
step $s$ between 0 and 1 from Table~\ref{tab:steps}.  The mean can rise
when a step is unscored, and the scorecard withholds $A$ when the weights in $S$ sum to
under 85 points. Our tables report the six step scores beside $A$.

Stage 1 lists the program's features and gives each feature a level from the priority of its
module and its scenario, which is normal use, an error case or a boundary case. Level L0 is the
normal use of a core feature, L1 an error or boundary case of a core feature or the normal use of
another feature, and L2 the remaining cases. A level-weighted variant of the accuracy weights each
file reference in scan evidence (S1) and each test case in test pass rate (S4) by the level of its
feature, and an item of level L$n$ weighs $1/(n+1)$.
The variant lowered five accuracies, and VisualVM's fell the most, from 74.7 to 74.1.

We scored three sets of ports with the verification scorecard:
\begin{itemize}
\item The \emph{clean builds} (Table~\ref{tab:clean}) are eleven ports, one per program, that
started from the program's original source with no KB beyond the plugin's shipped knowledge and
read no lesson of an earlier port. Ten of the programs are in Table~\ref{tab:runs}, and VisualVM is
additional in Table~\ref{tab:accuracy}. All clean builds ran plugin version 1.0.0-beta.21.
The clean build of cppcheck has no accuracy because the device check recorded no finding for it.
A port without a finding scores at most 82 of the 100 points. The device check failed SoapUI
although SoapUI passed nearly all of its device test cases: one failed case had neither a waiver
nor a revised test, and a test found that one press of Backspace deletes two characters. The
README of Avidemux attributes all of its failed device test cases to the program's own test
scripts, which fail in the same way on the Linux host.
\item The \emph{latest builds} (Table~\ref{tab:latest}) are eight ports of programs that also have a
clean build. They ran the
plugin's integration branch at version 1.0.0-beta.28, which merged 41 of the team's open pull
requests, with Claude Opus 5.5 on HarmonyOS PC devices.
\item The \emph{manual fixes} (Table~\ref{tab:accuracy}) are thirteen ports, one per program, that
read the KB, including the lessons of earlier ports, and that the team fixed by hand between
rounds. The manual fixes cover the twelve programs of Table~\ref{tab:runs} and VisualVM, which we
added later. The manual fixes started on plugin versions 1.0.0 to 1.0.0-beta.21.
The scorecard left blocker closure (S2) unscored for eight manual fixes, which leaves at most 77.5
of the 100 points and no accuracy. For seven of them we judged blocker closure
by reading the files the scorecard read. NotepadNext has no accuracy even with S2, because the device check recorded no finding for it.
The other twelve manual fixes received an accuracy from 71.8 to 87.8, and 80.2 on average.
Blocker closure and test pass rate disagree: GitLab Runner and JD-GUI closed at most
a third of their blockers but passed nearly all of their device test cases. Five of the manual
fixes that the test count rule warned for ran without stage 2, and stage 3 chose their test cases
itself. Without stage 2's list of required test cases, no rule ties the test cases to the program's
features, and a test pass rate of 100 shows only that the chosen cases passed.
\end{itemize}
The clean builds measure the pipeline without the knowledge that earlier ports collected. The
latest builds start with an empty KB but read the team's knowledge that the 41 pull requests
added to the plugin, and the manual fixes read the KB and were fixed by hand.

\begin{table}[!t]
\caption{Clean builds of eleven programs and their verification scorecard results. Each clean
build ported the program again from its original source without the knowledge from its earlier
ports. Step scores are in percent, \textbf{KLOC} is thousands of source lines, and \textbf{Tokens}
and \textbf{Hours} are billions of LLM tokens and active hours per 100 KLOC. A dash marks a missing
value, which the average leaves out, a pilcrow
blocker closure judged by reading, and a section sign a finding older than the port's report.}
\label{tab:clean}
\centering\scriptsize
\setlength{\tabcolsep}{3pt}
\begin{tabular}{llrrrrrrrrrrr}
\toprule
Port & Start & KLOC & Cases & Scan & Block. & Artif. & Pass & Verif. & Accept. & Acc. & Tokens & Hours \\
\midrule
Avidemux & 10-09 & 889.7 & 138 & 100 & 35.7$^{\P}$ & 95.1 & 55.8 & 70.0 & 80.3 & 65.8 & -- & -- \\
cJSON & 11-04 & 19.3 & 199 & 99.5 & 100 & 100 & 99.5 & 100 & 84.5 & 98.2 & 0.35 & 11.8 \\
cppcheck & 10-09 & 389.9 & 6,181 & 100 & 37.5$^{\P}$ & 87.2 & 98.6 & -- & 78.9 & -- & -- & -- \\
Gatling & 10-19 & 90.1 & 4 & 100 & 0$^{\P}$ & 98.5 & 100 & 100 & 78.1 & 75.2 & 0.06 & 4.1 \\
Git LFS & 10-09 & 69.1 & 1,217 & 100 & 9.1$^{\P}$ & 94.8 & 99.7 & 100$^{\S}$ & 86.6 & 77.7 & 0.44 & 22.4 \\
GitLab Runner & 10-11 & 206.6 & 2,085 & 100 & 21.4$^{\P}$ & 90.4 & 92.1 & 100 & 82.9 & 77.6 & 0.13 & 5.5 \\
Jenkins & 10-07 & 338.4 & 690 & 96.4 & 45.5 & 89.0 & 99.6 & 100 & 82.6 & 84.4 & 0.05 & 6.7 \\
JMeter & 11-22 & 256.6 & 238 & 100 & 57.1$^{\P}$ & 19.7 & 100 & 100 & 73.6 & 80.5 & 0.06 & 2.4 \\
SoapUI & 11-18 & 280.7 & 715 & 92.7 & 33.3$^{\P}$ & 100 & 99.6 & 0 & 79.0 & 63.8 & 0.09 & 12.5 \\
VisualVM & 11-18 & 412.3 & 152 & 100 & 0 & 96.7 & 96.1 & 100 & 83.9 & 74.5 & -- & -- \\
VLC & 10-07 & 740.4 & 95 & 100 & 45.5$^{\P}$ & 95.6 & 97.9 & 100$^{\S}$ & 80.9 & 84.9 & 0.06 & 14.1 \\
\midrule
\textbf{Average} &  & 335.7 & 1,065 & 99.0 & 35.0 & 87.9 & 94.4 & 87.0 & 81.0 & 78.3 & 0.16 & 9.9 \\
\bottomrule
\end{tabular}
\end{table}

\begin{table}[!t]
\caption{Latest builds of eight programs and their verification scorecard results. Each latest
build ran the plugin's integration branch with no KB beyond the plugin's shipped knowledge.}
\label{tab:latest}
\centering\scriptsize
\setlength{\tabcolsep}{3pt}
\begin{tabular}{llrrrrrrrrrrr}
\toprule
Port & Start & KLOC & Cases & Scan & Block. & Artif. & Pass & Verif. & Accept. & Acc. & Tokens & Hours \\
\midrule
Avidemux & 11-19 & 883.2 & 4 & 100 & 10.0$^{\P}$ & 87.5 & 100 & 100 & 88.1 & 77.4 & 0.01 & 0.4 \\
cppcheck & 11-19 & 389.9 & 6,082 & 100 & 0$^{\P}$ & 45.2 & 99.6 & 0 & 91.7 & 53.6 & 0.03 & 1.3 \\
Gatling & 11-19 & 90.1 & 4 & 100 & 0$^{\P}$ & 75.0 & 100 & 70.0$^{\S}$ & 83.8 & 68.2 & 0.10 & 4.3 \\
Git LFS & 11-19 & 69.1 & 1,227 & 100 & 14.3$^{\P}$ & 92.3 & 97.9 & 70.0 & 95.2 & 73.6 & 0.16 & 7.4 \\
GitLab Runner & 11-19 & 206.7 & 996 & 100 & 28.6 & 92.3 & 98.6 & 100$^{\S}$ & 93.5 & 82.2 & 0.05 & 3.1 \\
Jenkins & 11-19 & 310.2 & 4 & 99.0 & 20.0 & 85.7 & 100 & 100 & 83.8 & 79.0 & 0.03 & 1.9 \\
VisualVM & 11-19 & 412.3 & 12 & 93.7 & 0 & 91.7 & 100 & 100 & 82.1 & 74.1 & 0.02 & 0.7 \\
VLC & 11-19 & 739.7 & 4 & 100 & 30.0$^{\P}$ & 93.3 & 100 & 70.0 & 89.7 & 77.2 & 0.01 & 0.4 \\
\midrule
\textbf{Average} &  & 387.7 & 1,042 & 99.1 & 12.9 & 82.9 & 99.5 & 76.3 & 88.5 & 73.2 & 0.05 & 2.4 \\
\bottomrule
\end{tabular}
\end{table}

\begin{table}[!t]
\caption{October 2026 manual fixes of thirteen programs and their verification scorecard results. An
asterisk marks an upper bound, because the port's sessions also held earlier work. A dagger marks a
program ported again after its run in Table~\ref{tab:runs}, and a double dagger a program not in
Table~\ref{tab:runs}.}
\label{tab:accuracy}
\centering\scriptsize
\setlength{\tabcolsep}{3pt}
\begin{tabular}{llrrrrrrrrrrr}
\toprule
Port & Start & KLOC & Cases & Scan & Block. & Artif. & Pass & Verif. & Accept. & Acc. & Tokens & Hours \\
\midrule
Avidemux$^\dagger$ & 09-16 & 891.8 & 218 & 94.2 & 51.7$^{\P}$ & 100 & 95.9 & 70.0 & 74.4 & 79.3 & 0.75 & 11.4 \\
cJSON & 09-08 & 19.3 & 50 & 100 & 57.1 & 100 & 100 & 100 & 74.5 & 87.8 & 0.57$^{*}$ & 23.7$^{*}$ \\
cppcheck & 08-25 & 373.3 & 109 & 96.2 & 55.6$^{\P}$ & 100 & 100 & 100 & 75.0 & 87.0 & -- & -- \\
Gatling & 09-10 & 87.0 & 36 & 99.4 & 6.7 & 86.5 & 88.9 & 100$^{\S}$ & 70.6 & 71.8 & 1.43$^{*}$ & 31.5$^{*}$ \\
Git LFS & 08-27 & 71.5 & 478 & 72.7 & 57.1 & 100 & 100 & 100 & 76.5 & 84.3 & 0.07 & 5.6 \\
GitLab Runner & 09-04 & 206.5 & 1,156 & 95.8 & 11.1$^{\P}$ & 97.7 & 98.3 & 100$^{\S}$ & 74.1 & 76.2 & 0.20 & 6.5 \\
JD-GUI & 09-21 & 19.8 & 129 & 96.5 & 30.0 & 100 & 100 & 100 & 77.3 & 81.5 & 1.04$^{*}$ & 20.0$^{*}$ \\
Jenkins & 09-07 & 338.4 & 1,221 & 90.0 & 37.5$^{\P}$ & 96.8 & 98.0 & 100 & 75.4 & 81.3 & 0.41$^{*}$ & 67.4$^{*}$ \\
JMeter$^\dagger$ & 09-19 & 256.6 & 13 & 70.8 & 42.9$^{\P}$ & 99.1 & 92.3 & 100 & 84.6 & 79.5 & 0.39 & 4.9 \\
NotepadNext$^\dagger$ & 09-28 & 314.2 & 1,006 & 95.6 & -- & 100 & 94.7 & -- & 73.1 & -- & -- & -- \\
SoapUI$^\dagger$ & 09-17 & 280.7 & 51 & 100 & 13.3$^{\P}$ & 92.3 & 98.0 & 100$^{\S}$ & 89.2 & 78.2 & 0.78 & 48.2 \\
VisualVM$^\ddagger$ & 09-02 & 412.5 & 155 & 58.7 & 31.2$^{\P}$ & 75.0 & 99.4 & 100 & 82.0 & 74.7 & -- & -- \\
VLC & 08-27 & 732.4 & 833 & 98.8 & 53.8 & 62.5 & 91.1 & 100 & 75.8 & 81.3 & 0.48 & 9.0 \\
\midrule
\textbf{Average} &  & 308.0 & 420 & 89.9 & 37.3 & 93.1 & 96.7 & 97.5 & 77.1 & 80.2 & 0.61$^{*}$ & 22.8$^{*}$ \\
\bottomrule
\end{tabular}
\end{table}

\subsection{Comparison of the three sets}

\begin{figure}[!t]
\centering
\tikzset{cmplabel/.style={anchor=east, font=\scriptsize, inner sep=1pt},
  cmpvalue/.style={font=\scriptsize, inner sep=1pt}, cmptitle/.style={font=\small, inner sep=1pt},
  cmpup/.style={fill=cmpblue}, cmpdown/.style={fill=cmporange}, cmptotal/.style={fill=cmpgrey},
  cmpaxis/.style={draw=black!60, line width=0.4pt}}
\begin{tikzpicture}[x=1mm, y=1mm]
\node[cmplabel] at (0,-0.00) {S1 Scan evidence};
\node[cmplabel] at (0,-2.80) {S2 Blocker closure};
\node[cmplabel] at (0,-5.60) {S3 Artifact proof};
\node[cmplabel] at (0,-8.40) {S4 Test pass rate};
\node[cmplabel] at (0,-11.20) {S5 Independent verification};
\node[cmplabel] at (0,-14.00) {S6 Acceptance rules};
\node[cmplabel, font=\scriptsize\bfseries] at (0,-18.00) {Accuracy $A$};
\fill[cmpdown] (17.72,-1.00) rectangle (11.00,1.00);
\node[cmpvalue, anchor=east] at (10.40,-0.00) {$-1.46$};
\fill[cmpup] (17.72,-3.80) rectangle (19.23,-1.80);
\node[cmpvalue, anchor=west] at (19.83,-2.80) {$+0.33$};
\fill[cmpup] (17.72,-6.60) rectangle (18.96,-4.60);
\node[cmpvalue, anchor=west] at (19.56,-5.60) {$+0.27$};
\fill[cmpup] (17.72,-9.40) rectangle (23.70,-7.40);
\node[cmpvalue, anchor=west] at (24.30,-8.40) {$+1.30$ (7)};
\fill[cmpup] (17.72,-12.20) rectangle (26.00,-10.20);
\node[cmpvalue, anchor=west] at (26.60,-11.20) {$+1.80$};
\fill[cmpdown] (17.72,-15.00) rectangle (16.11,-13.00);
\node[cmpvalue, anchor=east] at (15.51,-14.00) {$-0.35$};
\fill[cmptotal] (17.72,-19.00) rectangle (26.41,-17.00);
\node[cmpvalue, anchor=west] at (27.01,-18.00) {$+1.89$};
\draw[cmpaxis] (17.72,2.0) -- (17.72,-20.00);
\node[cmptitle] at (18.70,4.6) {(a) Manual $-$ clean};
\node[cmpvalue] at (17.72,-22.20) {10 programs};
\fill[cmpdown] (56.67,-1.00) rectangle (49.91,1.00);
\node[cmpvalue, anchor=east] at (49.31,-0.00) {$-1.47$};
\fill[cmpup] (56.67,-3.80) rectangle (82.80,-1.80);
\node[cmpvalue, anchor=west] at (83.40,-2.80) {$+5.68$};
\fill[cmpup] (56.67,-6.60) rectangle (59.52,-4.60);
\node[cmpvalue, anchor=west] at (60.12,-5.60) {$+0.62$};
\fill[cmpup] (56.67,-9.40) rectangle (57.59,-7.40);
\node[cmpvalue, anchor=west] at (58.19,-8.40) {$+0.20$ (3)};
\fill[cmpup] (56.67,-12.20) rectangle (73.23,-10.20);
\node[cmpvalue, anchor=west] at (73.83,-11.20) {$+3.60$};
\fill[cmpdown] (56.67,-15.00) rectangle (50.69,-13.00);
\node[cmpvalue, anchor=east] at (50.09,-14.00) {$-1.30$};
\fill[cmptotal] (56.67,-19.00) rectangle (90.39,-17.00);
\node[cmpvalue, anchor=west] at (90.99,-18.00) {$+7.33$};
\draw[cmpaxis] (56.67,2.0) -- (56.67,-20.00);
\node[cmptitle] at (70.15,4.6) {(b) Manual $-$ latest};
\node[cmpvalue] at (56.67,-22.20) {8 programs};
\fill[cmpdown] (126.26,-1.00) rectangle (125.94,1.00);
\node[cmpvalue, anchor=east] at (125.34,-0.00) {$-0.07$};
\fill[cmpdown] (126.26,-3.80) rectangle (118.21,-1.80);
\node[cmpvalue, anchor=east] at (117.61,-2.80) {$-1.75$};
\fill[cmpdown] (126.26,-6.60) rectangle (123.78,-4.60);
\node[cmpvalue, anchor=east] at (123.18,-5.60) {$-0.54$};
\fill[cmpup] (126.26,-9.40) rectangle (129.16,-7.40);
\node[cmpvalue, anchor=west] at (129.76,-8.40) {$+0.63$ (2)};
\fill[cmpdown] (126.26,-12.20) rectangle (119.18,-10.20);
\node[cmpvalue, anchor=east] at (118.58,-11.20) {$-1.54$};
\fill[cmpup] (126.26,-15.00) rectangle (128.93,-13.00);
\node[cmpvalue, anchor=west] at (129.53,-14.00) {$+0.58$};
\fill[cmptotal] (126.26,-19.00) rectangle (113.89,-17.00);
\node[cmpvalue, anchor=east] at (113.29,-18.00) {$-2.69$};
\draw[cmpaxis] (126.26,2.0) -- (126.26,-20.00);
\node[cmptitle] at (121.53,4.6) {(c) Latest $-$ clean};
\node[cmpvalue] at (126.26,-22.20) {7 programs};
\draw[cmpaxis, densely dotted] (-38,-16.00) -- (138.16,-16.00);
\end{tikzpicture}
\caption{Accuracy differences between two sets of ports, by scorecard step, over the programs that
both sets scored: (a) manual fixes minus clean builds, (b) manual fixes minus latest builds and (c)
latest builds minus clean builds. A bar is the step's weight times the difference of its mean scores, divided by
100. The S4 bar covers only the programs where both ports ran at least one test case per stage 1
feature, and the number in parentheses counts them. The accuracy bar adds up the six bars. Blue marks the steps where
the first set scores higher, and red the steps where the second set does.}
\label{fig:compare}
\end{figure}
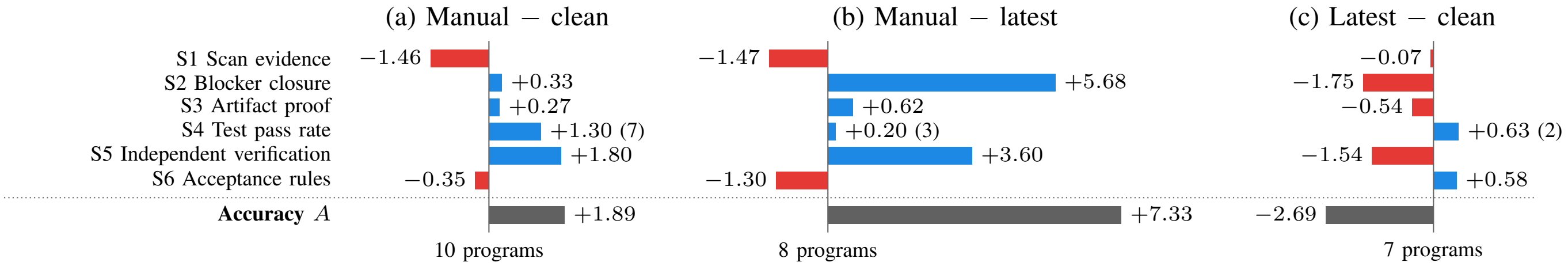

Figure~\ref{fig:compare} compares two sets at a time over the programs that both sets scored.
Test pass rate (S4) scores the share of test cases that passed, and four latest builds ran only 4
test cases. S4 is therefore compared only over full test runs, where both ports ran a test case per stage 1 feature. The manual fixes score 1.89 points of accuracy above the clean builds. The clean builds score higher on acceptance
rules (S6), because version 1.0.0-beta.21 has a write hook that applied 63 rules to each stage file
and showed each warning to the agent. The clean builds also score higher on scan evidence (S1),
because the manual fixes cite knowledge documents, files their repository does not hold and lines
past the end of a file. The manual fixes score higher on the other four steps: most on independent
verification (S5), because the device check failed SoapUI's clean build, and second on test pass
rate (S4), because the team mainly fixed failed test cases between rounds.

The manual fixes score 7.33 points above the latest builds. The latest builds lose most on blocker
closure (S2) and on independent verification (S5), where the device check failed cppcheck's latest
build, score lower on S4, and score higher on scan evidence (S1) and acceptance rules (S6).

Over the seven programs that both sets scored, the latest builds have a mean accuracy of 76.0 and
the clean builds 77.2. The latest builds score 1.2 points lower, and 2.69 points lower when S4
counts only full test runs. The latest builds score higher on acceptance rules (S6) and S4, and lose most on blocker
closure (S2) and independent verification (S5), where three of them received only medium
confidence. Over the five programs that record tokens and hours in both sets, the clean builds used
6.6 times the active hours and 2.6 times the LLM tokens of the latest builds.

In total over the six programs that record tokens and hours in their latest build and manual fix,
the latest builds used 0.6 billion tokens and 27.8 hours, and the manual
fixes at most 13.32 billion tokens and 440.1 hours, 22 times the tokens and 16 times the hours.
Each manual fix spans several rounds of fixes by hand, and each latest build ran once without
human input.

\section{Conclusion}

We extended and evaluated the porting plugin, whose LLM agent pipeline ports desktop software to HarmonyOS PC by making the
build succeed and replacing each platform capability the target lacks. The plugin ported twelve Java, Go and C/C++ programs. Five ports reached a complete adaptation,
all twelve compiled completely for the target, and the device check passed eight of the ten ports it
ran on. Every stage instruction but one stayed under 120 lines, while what differed
between programs went into 4,396 knowledge documents. The KB answered 41 of the 85 capability decisions (\pct{48.2}). We scored the ports with a verification scorecard
that weights six checks of the stage files and the device and counts a blocker as closed only
when a resolved issue or an applied patch records its fix. The manual fixes, which read the KB and
were fixed by hand over several rounds, received an accuracy of 80.2 on average. The clean builds
ported their programs again without the knowledge from earlier ports, and the latest builds ran the
plugin's integration branch once without human input. Over the seven programs that both sets
scored, the clean builds received an accuracy of 77.2 on average and the latest builds 76.0, 1.2
points lower. The clean builds used 6.6 times the active hours and 2.6 times the LLM tokens of the latest builds.
The latest builds lost most on blocker closure and independent verification, but used 22 times
fewer LLM tokens and 16 times fewer active hours than the manual fixes.

\scriptsize
\linespread{0.93}\selectfont
\raggedcolumns
\begin{multicols}{2}

\end{multicols}

\end{document}